\documentclass[aps,prl,reprint,longbibliography,superscriptaddress]{revtex4-2}
\usepackage{mathrsfs}
\usepackage{amsmath,gensymb}
\usepackage{amsfonts}
\usepackage{amssymb}
\usepackage{amsthm}
\usepackage{graphicx}
\usepackage{natbib}
\usepackage{color}

\usepackage[
pdffitwindow=true,
colorlinks=true,
frenchlinks=false,
linkcolor=blue,
anchorcolor=blue,
citecolor=blue,
filecolor=blue,
urlcolor=blue,
bookmarks=true,
bookmarksopen=true,
bookmarksnumbered=true,
bookmarksopenlevel=1,
plainpages=false,
pdfpagelabels=true,
breaklinks
]{hyperref}
\usepackage{bm}
\usepackage[caption=false]{subfig}
\usepackage{verbatim}
\usepackage[per-mode=symbol,separate-uncertainty]{siunitx}

\begin{document}
	
	\title{Dielectric Engineering of Rashba Spin-Orbit Coupling at Oxide Interfaces}
	
	\author{Janine G\"uckelhorn}
	\email{jguckelhorn@icmab.es}
	\affiliation{Institut de Ci\'encia de Materials de Barcelona (ICMAB-CSIC), Campus de la UAB, Bellaterra, Catalonia, Spain.}
	\author{Sergi Plana-Ruiz}
	\affiliation{Unitat de Cristal\textperiodcentered{}lografia i Mineralogia, Departament de Geologia, Universitat Aut\`onoma de Barcelona, Catalonia, Spain}
	\author{Gyanendra Singh}
	\affiliation{Institut de Ci\'encia de Materials de Barcelona (ICMAB-CSIC), Campus de la UAB, Bellaterra, Catalonia, Spain.}
	\author{Saul Estandia Rodriguez}
	\affiliation{Institut de Ci\'encia de Materials de Barcelona (ICMAB-CSIC), Campus de la UAB, Bellaterra, Catalonia, Spain.}
	\author{Roger Guzman}
	\affiliation{Institut de Ci\'encia de Materials de Barcelona (ICMAB-CSIC), Campus de la UAB, Bellaterra, Catalonia, Spain.}
	\author{Kapil Gupta}
	\affiliation{Catalan Institute of Nanoscience and Nanotechnology (ICN2), CSIC and BIST, Campus de la UAB, Bellaterra, Catalonia, Spain.}
	\author{Fernando Gallego}
	\affiliation{Laboratoire Albert Fert, CNRS, Thales, Universit\'e Paris Saclay, Palaiseau, France.}
	\author{Luis M. Vicente-Arche}
	\affiliation{Laboratoire Albert Fert, CNRS, Thales, Universit\'e Paris Saclay, Palaiseau, France.}
	\author{Manuel Bibes}
	\affiliation{Laboratoire Albert Fert, CNRS, Thales, Universit\'e Paris Saclay, Palaiseau, France.}
	\author{Jaume G\'azquez}
	\affiliation{Institut de Ci\'encia de Materials de Barcelona (ICMAB-CSIC), Campus de la UAB, Bellaterra, Catalonia, Spain.}
	\author{Gervasi Herranz}
	\email{gherranz@icmab.es}
	\affiliation{Institut de Ci\'encia de Materials de Barcelona (ICMAB-CSIC), Campus de la UAB, Bellaterra, Catalonia, Spain.}

	\date{\today}
	
	\begin{abstract}
	Controlling spin-orbit interactions is essential for designing quantum and spintronic devices. Two-dimensional electron gases at oxide interfaces exhibit strong Rashba spin-orbit coupling driven by inversion symmetry breaking, providing a versatile platform for tuning these interactions. Existing strategies rely primarily on external electric fields or interface engineering, while the role of the host crystal properties has remained largely unexplored. Here, we demonstrate that the dielectric susceptibility of the host material offers a powerful route to control Rashba spin-orbit coupling. By enhancing the dielectric polarizability of SrTiO$_3$ through Ca substitution, we achieve a substantial increase in the Rashba coefficient. Four-dimensional scanning transmission electron microscopy reveals only minor changes in the interfacial lattice distortions across different Ca contents, supporting the central role of the host dielectric response. Our results establish dielectric engineering of the host material as a general strategy for tailoring spin-orbit interactions in oxide quantum materials.
		
	\end{abstract}
	
	\maketitle
	
	Oxide interfaces are promising building blocks for low-power spintronic and quantum devices owing to the interplay of charge, spin, orbital and lattice degrees of freedom \cite{Varignon2018,Ramesh2021}. In particular, two-dimensional electron gases (2DEGs) hosted by SrTiO$_3$ (STO) exhibit long spin lifetimes \cite{Jin2017} and electrically tunable spin-charge interconversion \cite{Caviglia2010,Shanavas2014}, making them attractive for spin transistors, spin-orbit qubits and spin-orbit torque devices.
	
	A defining property of oxide 2DEGs is the Rashba spin-orbit coupling (SOC) arising from inversion symmetry breaking at the interface and the associated built-in electric field. Strong Rashba SOC has been observed in STO-based heterostructures such as LaAlO$_3$ (LAO)/STO and AlO$_x$/STO \cite{Ohtomo2004,Caviglia2010,Rodel2016,Vaz2019}, where the interfacial electric field lifts the spin degeneracy of the electronic bands. Although Rashba SOC can be tuned electrostatically through gate voltages \cite{Caviglia2010,Shanavas2014}, and interface engineering has been shown to modify the Rashba interaction \cite{Omar2022}, these approaches primarily focus on controlling the interface itself. Whether the dielectric properties of the host material can provide an independent route for engineering Rashba SOC remains an open question.
	
	While first-principles calculations predict that increased material polarizability enhances Rashba SOC\,\cite{Khalsa2013}, experimental verification is still lacking. This predicted enhancement stems from two main effects: polar lattice displacements and the polarization of atomic orbitals by the interfacial electric field. Interface engineering has already highlighted the importance of lattice distortions; for example, inserting a buffer layer into the LAO/STO heterostructure successfully modulates these interfacial distortions and thus the Rashba SOC\,\cite{Omar2022}. To systematically test the impact of polarizability, STO serves as an ideal model system due to its exceptionally large, tunable dielectric susceptibility.  As a quantum paraelectric, its dielectric response is strongly enhanced by proximity to a ferroelectric instability \cite{Mueller1979,Hemberger1996}. Ferroelectric order can be induced through isotopic substitution, epitaxial strain or partial substitution of Sr by Ca \cite{Uwe1976,Itoh1999,Bednorz1984}, providing a tuning knob to systematically increase the dielectric polarizability. 
	
	Here, we investigate whether the dielectric susceptibility of the host material can serve as an intrinsic tuning parameter for Rashba SOC. To this end, we form two-dimensional electron gases at AlO$_\mathrm{x}$/Sr$_{1-x}$Ca$_x$TiO$_3$ (Ca-STO) interfaces, where partial substitution of Sr by Ca enhances the dielectric polarizability of the host. We determine the Rashba coefficient from gate-dependent weak-antilocalization measurements on samples with Ca concentrations $x=0, 0.01, 0.02$ and $0.03$, and observe a pronounced increase in SOC with increasing Ca doping. To identify possible interface engineering effects, we employ four-dimensional scanning transmission electron microscopy (4D-STEM), which reveals only minor variations in the polar lattice distortions across the series. Together, these results identify the dielectric response of the host crystal as the dominant materials parameter governing Rashba SOC, establishing dielectric susceptibility as a new design principle for engineering spin-orbit materials.
	
\begin{figure}[t]
		\centering
		\includegraphics[width=0.5\textwidth]{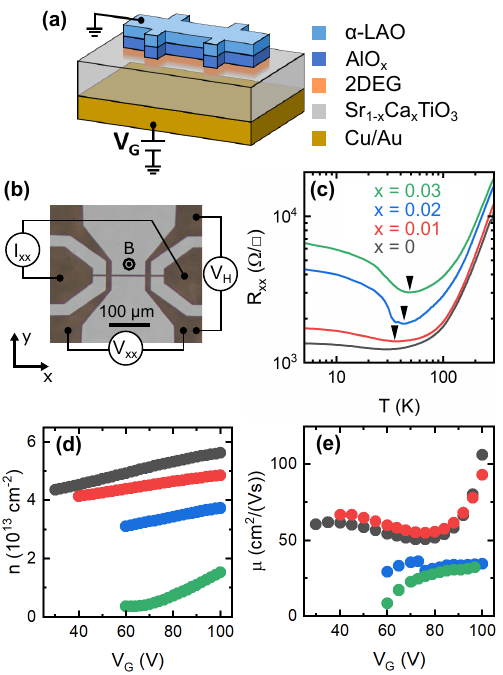}
		\caption{
			{Transport properties of 2DEGs formed at AlO$_\mathrm{x}$/Ca-STO interfaces.}
			(a) Schematic sketch of a typical sample. (b) Optical microscope image of a typical AlO$_\mathrm{x}$/Ca-STO Hall bar device including the measurement configuration. (c) Temperature dependence of the longitudinal sheet resistance $R_{xx}=V_{xx}/I_{xx}$ in 2DEGs formed at AlO$_\mathrm{x}$/Ca-STO interfaces with different Ca concentration $x$. (d) Carrier density $n$ and (e) the corresponding mobility $\mu$ as a function of the gate voltage $V_\mathrm{G}$ for the four different Ca contents at $T=\qty{5}{\kelvin}$.}
		\label{fig:figure1}
	\end{figure}

	Building on this promising approach, we characterize our highly polarizable samples by measuring their transport properties using Hall bar devices. As illustrated in Fig.\,\ref{fig:figure1}\,(a) and (b), AlO$_\mathrm{x}$ Hall bars were defined on Ca-STO substrates, where a 2DEG forms at the interface (Appendix A in the End Matter). 
	Figure\,\ref{fig:figure1}\,(c) shows the temperature dependence of the longitudinal sheet resistance $R_{xx}$ upon cooling for all four samples ($x=0,0.01,0.02,0.03$). The undoped STO sample ($x=0$) shows metallic behavior down to 5K consistent with previously reported results\,\cite{Ohtomo2004,Biscaras2010,Herranz2015,Hurand2015,Vaz2019}. However, for Ca-STO samples, a clear kink can be observed at low temperatures (indicated by arrows in Fig.\,\ref{fig:figure1}(c)). As previously reported in bulk electron-doped Ca-STO\,\cite{Rischau2017} and in other 2DEGs based on Ca-STO\,\cite{Brehin2020,Brehin2023}, this minimum can be correlated with the emergence of ferroelectricity. 
	As expected, the minimum shifts towards higher temperatures for an increase in $x$. 
	
	To determine the total carrier density $n$ in the 2DEG of the different samples, we performed Hall effect measurements in combination with gate capacitance measurements at $T=\qty{5}{\kelvin}$\,\cite{Biscaras2012, Kim2010, Ohtsuka2010} (see Supplemental Material (SM)\,\footnote[1]{Supplemental Material available at [url] provides information on the carrier density extraction, additional magnetotransport data for different gate voltages ranges and temperatures and a detailed description of the 4D-STEM measurements and their analysis.}). The carrier density $n$ and the corresponding electron mobility $\mu$ are plotted as a function of the gate voltage in Fig.\,\ref{fig:figure1}(d) and (e), respectively. For all four Ca concentrations, the carrier density increases monotonically with increasing $V_\mathrm{G}$. Notably, $n$ decreases with increasing Ca content $x$ across the entire range of $V_\mathrm{G}$.
	The mobility exhibits two different behaviors depending on the doping level. For low Ca doping ($x=0, 0.01$), we initially observe a slight decrease in $\mu$ with increasing gate voltage, followed by a significant increase at high $V_\mathrm{G}$. In contrast, for higher Ca doping ($x=0.02,0.03$), the mobility shows an overall increase with increasing gate voltage, which appears to saturate at high $V_\mathrm{G}$. Overall, $\mu$ is lower for higher Ca doping compared to lower doping levels.
	The observed decrease in both $n$ and $\mu$ with increasing Ca concentration suggests that the increase in absolute sheet resistance observed in Fig.\,\ref{fig:figure1}\,(c) originates from a combination of reduced carrier density and enhanced scattering.
	
	\begin{figure*}[t]
		\centering
		\includegraphics[width=\textwidth]{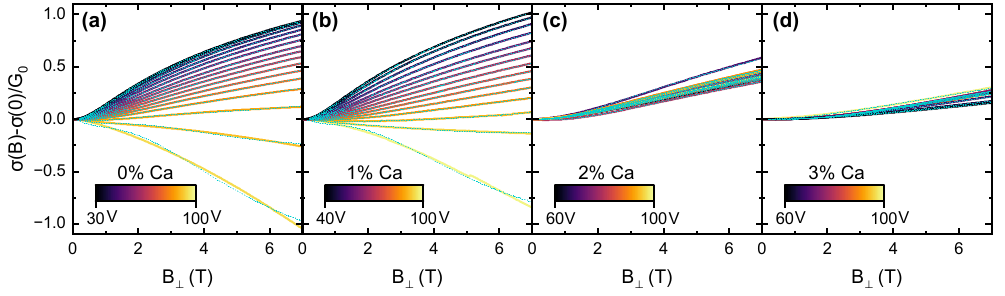}
		\caption{
			{Analysis of the spin-orbit coupling at AlO$_\mathrm{x}$/Ca-STO interfaces with different Ca contents $\mathbf{x}$.}
			(a-d) Normalized magnetoconductance as a function of the magnitude of the out-of-plane magnetic field $B_\perp$ for the four AlO$_\mathrm{x}$/Ca-STO samples with Ca concentration $x=0,0.01,0.02,0.03$ at $T=\qty{5}{\kelvin}$. The fitted curves based on Eq.\eqref{eq:WAL} (dashed blue lines) show good agreement with the magnetoconductance data.}
		\label{fig:figure3}
	\end{figure*}
	
	To assess the influence of the Ca substitution and thus polarizability on the spin-orbit interaction, we measured the magnetoconductance $\sigma=1/R_\mathrm{xx}$ as a function of the out-of-plane magnetic field $B_\perp$ for different gate voltages. The normalized magnetoconductance is shown in Fig.\,\ref{fig:figure3} for all four samples. 
	As expected from the previous results, the magnetoconductance decreases with increasing Ca doping for the chosen gate voltage range.
	For $x=0$ and $0.01$ (Fig.\,\ref{fig:figure3}\,(a,b)), we find the expected gate dependence of the magnetoconductance already observed in similar 2DEG systems. In LAO/STO systems, a positive magnetoconductance is observed for negative gate voltages -- or, in our case, for small $V_\mathrm{G}$ -- where the quantum well is depleted\,\cite{Caviglia2010,Hurand2015,Herranz2015,Singh2017}. This behavior is consistent with the weak-localization scenario in the presence of weak SOC. The magnetoconductance becomes negative with increasing $V_\mathrm{G}$ due to enhanced SOC. In contrast, $x=0.02$ and $x=0.03$ (Fig.\,\ref{fig:figure3}\,(c,d)) exhibit positive magnetoconductance over the whole gate voltage range.
	
	\begin{figure}[t]
		\centering
		\includegraphics[width=0.5\textwidth]{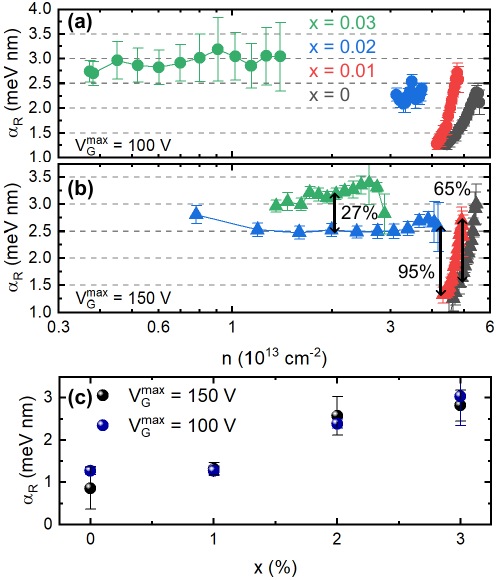}
		\caption{
			{Electrostatic modulation of the Rashba coefficient ${\alpha}_\mathrm{R}$.}
			(a,b) Spin-orbit coupling constant $\alpha_\mathrm{R}$ as a function of the carrier density at $T=\qty{5}{\kelvin}$ for different Ca concentrations $x$ for a maximum applied gate voltage of (a) $V_\mathrm{G}^\mathrm{max}=\qty{100}{V}$ and (b) $V_\mathrm{G}^\mathrm{max}=\qty{150}{V}$. 
			(c) Rashba coefficient $\alpha_\mathrm{R}$ versus Ca content $x$ extracted from (a) for  $V_\mathrm{G}^\mathrm{max}=\qty{100}{V}$(blue)  and (b) for  $V_\mathrm{G}^\mathrm{max}=\qty{150}{V}$ (black). Because the extraction at a fixed $n$ was not possible, the smallest common carrier density range across all four x was used, resulting in coefficients of variation of 40\% and 19\% for $V_\mathrm{G}^\mathrm{max}=\qty{100}{V}$ and $V_\mathrm{G}^\mathrm{max}=\qty{150}{V}$, respectively.
			The error bars are derived from fitting Eq.\,\eqref{eq:WAL} to the magnetoconductance data.}
		\label{fig:figure4}
	\end{figure}
	
	To quantitatively compare the samples as a function of the Ca substitution level $x$, we evaluate the gate-dependent magnetotransport within the framework of weak-localization theory. 
	We model how spin-orbit-induced phase breaking modulates the quantum corrections to the magnetoconductance $\Delta\sigma(B)=\sigma(B)-\sigma(0)$ to extract the characteristic spin-relaxation time $\tau_\mathrm{SO}$\,\cite{Maekawa1981,Hikami1980}.
	Because the D'yakonov-Perel' mechanism governs spin relaxation in the 2DEG, $\tau_\mathrm{SO}$ directly yields the Rashba SOC coefficient $\alpha_\mathrm{R}$\,\cite{Dyakonov1972} (see Appendix B in the End Matter).
	
	The extracted Rashba coefficient $\alpha_\mathrm{R}$ is plotted against the charge carrier density $n$ at $T = \qty{5}{\kelvin}$ in Fig.\,\ref{fig:figure4}. We observe a distinct difference in the behavior of $\alpha_\mathrm{R}$ between low and high Ca content for two different gate voltage ranges with maximum applied gate voltage $V_\mathrm{G}^\mathrm{max} = \qty{100}{V}$ (Fig.\,\ref{fig:figure4}(a)) and $V_\mathrm{G}^\mathrm{max} = \qty{150}{V}$ (Fig.\,\ref{fig:figure4}(b)). For $x = 0$ and $0.01$, $\alpha_\mathrm{R}$ increases monotonically with increasing $n$, as expected for a system governed by Rashba-type spin-orbit interaction. Such an increase in $\alpha_\mathrm{R}$ with $V_\mathrm{G}$ or $n$ has previously been reported in several LAO/STO-based 2DEG systems\,\cite{Caviglia2010,Hurand2015,Herranz2015,Singh2017}.
	Interestingly, for higher doping levels ($x = 0.02$ and $0.03$), $\alpha_\mathrm{R}$ exhibits no significant dependence on $n$ across the measured range. Despite this weak dependence, the spin-orbit relaxation time is inversely proportional to the elastic scattering time ($\tau_\mathrm{SO} \propto \tau_\mathrm{e}^{-1}$), providing a quantitative and unambiguous indication of the D'yakonov-Perel' spin relaxation mechanism associated with Rashba coupling\,\cite{Caviglia2010} (see SM\,\footnotemark[1]).  This weak dependence of $\alpha_\mathrm{R}$ with $n$ or $V_\mathrm{G}$, respectively, in the highly Ca-doped regime may suggest a saturation of the built-in electric field,  as the latter is not only dependent on the gate voltage, but is also affected by the enhanced polarizability of the material.
	
	Most importantly, the Rashba coefficient $\alpha_\mathrm{R}$ increases significantly with increasing Ca doping $x$. While it is experimentally challenging to match all four samples at an identical carrier density, the data nonetheless reveal a clear and consistent trend: $\alpha_\mathrm{R}$ is notably enhanced with increasing $x$ when comparing pairs of samples at the same $n$ as indicated by arrows in Fig.\,\ref{fig:figure4}\,(b). The magnitude of this enhancement varies between sample pairs.
	To better compare the different doping levels, we plotted $\alpha_\mathrm{R}$ determined at $T=\qty{5}{\kelvin}$ as a function of the Ca content $x$ in Fig.\,\ref{fig:figure4}\,(c). For both $V_\mathrm{G}^\mathrm{max} = \qty{100}{V}$ and $V_\mathrm{G}^\mathrm{max} = \qty{150}{V}$ we have chosen the smallest common carrier density range across all $x$. Although the variation of $n$ is larger for $V_\mathrm{G}^\mathrm{max} = \qty{100}{V}$ than for $V_\mathrm{G}^\mathrm{max} = \qty{150}{V}$, both datasets show a clear increase of $\alpha_\mathrm{R}$  with increasing Ca doping.
	
	Note that this observed behavior measured at $T=\qty{5}{\kelvin}$, i.e., sufficiently far from the ferroelectric transition $T_\mathrm{c}$, can change at elevated temperatures. Around the transition temperature  $T_\mathrm{c}$, this trend is superimposed to an additional effect coming from the temperature-dependent enhancement of the mobility, which modifies the scattering rates that enter the analysis based on weak-localization theory, leading to a reduction of the Rashba parameter around the transition. This secondary effect does not alter the correlation between $\alpha_\mathrm{R}$ and Ca doping $x$, but reflects the influence of ferroelectric fluctuations in the analysis (see SM\,\footnotemark[1]).

	To investigate possible contributions of polar lattice distortions to the Rashba SOC enhancement, we carried out 4D-STEM experiments at room temperature, enabling access to the structural information at the nanoscale.
	Diffraction patterns were acquired for samples with Ca concentrations of $x = 0.01$ and $x = 0.03$, allowing us to map the polar displacements from the asymmetry of the Kikuchi bands\,\cite{Caretta2023,Shao2023,Zhang2025}. More specifically, polar atomic displacements break the inversion symmetry of the crystal potential, leading to a measurable asymmetry in the Kikuchi band intensities in the diffraction pattern. Quantifying this asymmetry allows to determine the direction and relative magnitude of local polar displacements (see SM\,\footnotemark[1]).
	
	\begin{figure*}[t]
		\centering
		\includegraphics[width=\textwidth]{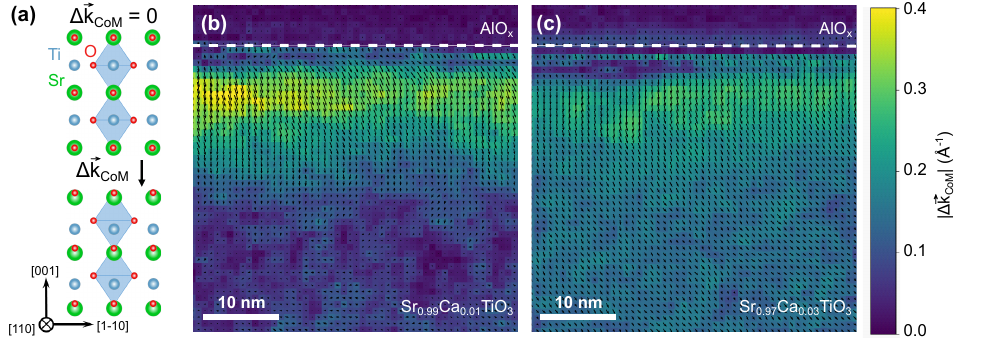}
		\caption{ 
			{Effect of Ca substitution on polar displacements.}
			(a) Schematics illustrating the relative displacements of Ti and O atoms for the case of no shift $(\Delta \vec{k}_\mathrm{CoM} =0)$ and for a center-of-mass intensity shift $\Delta \vec{k}_\mathrm{CoM}$ directed along $[00\bar{1}]$ (downward). (b,c) Real-space maps of the center-of-mass shift $\Delta \vec{k}_\mathrm{CoM}$ associated with the Kikuchi bands for Ca doping of (b) $x = 0.01$ and (c) $x = 0.03$. The vector center-of-mass field (arrows) is overlaid on a background representing the magnitude of the shift $|\Delta \vec{k}_\mathrm{CoM}|$ (color bar).}
		\label{fig:figure5}
	\end{figure*}
	
	Figure\,\ref{fig:figure5} shows maps of the intensity center-of-mass (CoM) shift $\Delta \vec{k}_\mathrm{CoM}$ derived from the 4D-STEM diffraction patterns for both samples. The direction and length of the arrows reflect the polar lattice displacements, as indicated in Fig.\,\ref{fig:figure5}\,(a). 
	Overall, both Ca contents $x=0.01$ and $x=0.03$ shown in Fig.\,\ref{fig:figure5}\,(b) and (c), respectively, exhibit relatively comparable maps. 
	In both Ca-STO substrates, the CoM vectors are oriented downward indicating that the center of positive charge is displaced toward the bulk.
	This can be viewed as the oxygen sublattice being shifted toward the interface relative to Ti, resulting in a local polarization pointing into the bulk (cf. Fig.\,\ref{fig:figure5}\,(a)). While the direction of the CoM shift is approximately homogeneous in the region of Ca-STO adjacent to the interface, its magnitude reveals a more inhomogeneous behavior.
	In the immediate vicinity of the interface, where the 2DEG forms, the vertical asymmetry remains small but finite; it becomes more pronounced farther from the interface, where oxygen vacancies are probably predominantly located. In this region the intensity shift $\Delta \vec{k}_\mathrm{CoM}$ is slightly more pronounced for $x=0.01$ than for $x=0.03$.
	Toward the bulk, the asymmetry becomes nearly zero for $x = 0.01$ (Fig.\,\ref{fig:figure5}\,(b)), while for $x = 0.03$ it is reduced relative to the interface but remains finite (Fig.\,\ref{fig:figure5}\,(c)). This indicates that the CoM behavior depends on the Ca concentration in the bulk Ca-STO region. For $x=0.01$, the absence of a detectable CoM signal is consistent with either very weak polar distortions or randomly oriented displacements that average to zero within the probed volume. 
	In contrast for $x=0.03$, a small but finite CoM shift, with both vertical and horizontal components, might reflect the development of locally correlated polar distortions with a preferred orientation, which may arise from local symmetry breaking, octahedral tilts, and strain accommodation around the substituted Ca ions. 
	Such short-range distortions may persist even above $T_\mathrm{C}$, despite the absence of long-range ferroelectric order. However, contributions from dynamical diffraction, thickness variations, and slight misorientation cannot be fully excluded.
	
	In addition, atomic displacements were mapped in real space using annular bright-field STEM images, revealing similar lattice distortions for both Ca contents at the interface region consistent with the 4D-STEM analysis (see SM\,\footnotemark[1]). The picometer-scale ionic displacements are comparable to those reported in room-temperature studies of LAO/STO interfaces\,\cite{Cantoni2012,Gazquez2017} as well as LAO/LFO/STO heterostructures, where the LFO layer was used to modulate the lattice polarization\,\cite{Omar2022}.
	Overall, both Ca-STO samples exhibit similar displacements, indicating no significant correlation between the amplitude of the displacements and the Ca doping within the explored range.  Note that 4D-STEM measurements were performed at room temperature, well above the ferroelectric transition temperatures of the samples, which prevents us from directly assessing the influence of ferroelectricity on the ionic displacements.
	
	Our observations are consistent with the prediction of Khalsa \textit{et al.}\,\cite{Khalsa2013} that increased material polarizability enhances Rashba SOC. However, they differ from the microscopic mechanisms found by Omar \textit{et al.}\,\cite{Omar2022} who, using a similar structural analysis, demonstrated that the asymmetric hybridization through the interface modifies the Ti-O lattice distortions, leading to an enhanced Rashba coefficient. In contrast, in our systems the Rashba spin-orbit coupling increases with Ca content despite the absence of a corresponding enhancement in the polar lattice displacements measured at room temperature. Instead, the lattice polarization remains comparable to, or even decreases slightly with increasing Ca concentration. These observations indicate that the enhancement of Rashba SOC cannot be explained solely by static structural signatures, pointing at a crucial role of the host polarizability.
	Additionally, the lattice configuration and interfacial electrostatic landscape  may evolve upon cooling below the ferroelectric transition temperature, where the transport measurements are performed. Temperature-dependent ferroelectric distortions or enhanced local polar fluctuations could further strengthen inversion symmetry breaking at the interface and contribute to the observed increase in $\alpha_\mathrm{R}$. Distinguishing between these scenarios will require direct low-temperature structural characterization and remains an important challenge for future work.
	
	In summary, we have demonstrated a systematic enhancement of Rashba spin-orbit coupling in 2DEGs at AlO$_\mathrm{x}$/Sr$_{1-x}$Ca$_x$TiO$_3$ interfaces upon Ca substitution ($x=0-0.03$), accompanied by reduced carrier density and increased scattering. Most strikingly, the Rashba coefficient $\alpha_\mathrm{R}$ increases strongly with Ca content and becomes nearly independent of carrier density at higher doping, in stark contrast to conventional SrTiO$_3$-based 2DEGs. Complementary 4D-STEM measurements reveal that the interfacial lattice distortions remain largely unchanged across the investigated Ca concentrations at room temperature. While our results are consistent with the theoretical prediction that enhanced dielectric susceptibility promotes Rashba spin-orbit coupling, they indicate that this enhancement cannot be rationalized solely in terms of lattice polarization. Instead, our findings identify the dielectric response of the host crystal itself as a key materials parameter governing Rashba interactions and establish host dielectric engineering as a complementary strategy to interface engineering for controlling spin-orbit coupling in oxide quantum materials.
	
	\section{Acknowledgments}
	We gratefully acknowledge financial support from Projects No. PID2023-152225NB-I00, Severo Ochoa MATRANS42 (No. CEX2023-001263-S) of the Spanish Ministry of Science and Innovation (Grant No. MICIU/AEI/10.13039/501100011033 and FEDER, EU)"), Projects No. TED2021-129857B-I00 and PDC2023-145824-I00, funded by MCIN/AEI/10.13039/501100011033 and European Union NextGeneration EU/PRTR and by the Generalitat de Catalunya (2021 SGR 00445, 2021 SGR 00804). Furthermore, the authors acknowledge the use of instrumentation as well as the technical advice provided by the Joint Electron Microscopy Center at ALBA (JEMCA) and funding from Grant IU16-014206 (METCAM-FIB) to ICN2 funded by the European Union through the European Regional Development Fund (ERDF), with the support of the Ministry of Research and Universities, Generalitat de Catalunya. RG was supported by the grant awarded through the ALBA open call for proposals (20240320015). SE acknowledges financial support from PTA2023-023170-I, funded by MCIU/AEI/10.13039/501100011033 and by the European Social Fund Plus (ESF+). MB, FG and LMVA acknowledge financial support from ERCAdG "FRESCO" 833973.	
	
%


\onecolumngrid 

\bigskip
\begin{center}
	\textbf{\large End Matter}
\end{center}
\bigskip

\twocolumngrid

\appendix
\setcounter{secnumdepth}{2} 
	
\section{Sample preparation and measurement configuration}
The sample substrates are as received (001)-oriented crystals from SurfaceNet for the Ca-STO samples, and from Crystec for the undoped STO. The Hall bar devices with a length of \qty{100}{\micro\meter} and a width of \qty{5}{\micro\meter} were prepared using lithography and consist of  a \qty{2.8}{\nano\meter} (\qty{1.8}{\nano\meter} for STO) thick Al layer deposited via magnetron sputtering at room temperature. The Al layer oxidizes during formation of the interface, generating the oxygen vacancies responsible for electron doping\,\cite{Rodel2016,Vaz2019}. The samples are capped with amorphous LAO (Al$_2$O$_3$ for STO) deposited \textit{ex situ} by PLD and \qty{5}{\nano\meter} Cu and \qty{50}{\nano\meter} Au are deposited on the backside of the substrate via thermal evaporation to allow for electrostatic control.
STEM lamellae were prepared from planar samples grown under the same conditions as the transport devices.
Transport measurements were performed in a Quantum Design PPMS using dc excitation (Keithley 2611 Sourcemeter), with simultaneous longitudinal and Hall-voltage measurements (Keithley 2000 Multimeter). Back-gate voltage was applied using a Keithley 2400. After each cool-down, the gate voltage was increased to $V_\mathrm{G}^\mathrm{max}$ and subsequently cycled repeatedly between $V_\mathrm{G}^\mathrm{max}$ and a minimum voltage $V_\mathrm{G}^\mathrm{min}$, chosen according to Ca concentration. As the absolute value of $R_\mathrm{xx}$ increases with increasing Ca concentration $x$, we decrease $V_\mathrm{G}$ as much as possible before it reaches an insulating behavior. 
\bigskip
	
\section{Analysis of the spin-orbit coupling parameters}
The spin-orbit relaxation time $\tau_\mathrm{SO}$ was extracted by fitting the normalized magnetoconductance $\Delta\sigma(B)=\sigma(B)-\sigma(0)$ to the Maekawa-Fukuyama formula\,\cite{Maekawa1981,Hurand2015} in the diffusive regime, neglecting the Zeeman splitting,
	\begin{align}
	\frac{\Delta\sigma(B)}{G_0} = &-\psi\left[ \frac{1}{2}+\frac{B_e}{B}\right] + \frac{3}{2}\psi\left[ \frac{1}{2}+\frac{B_\phi+B_\mathrm{SO}}{B}\right] \nonumber\\
	&-\frac{1}{2}\psi\left[ \frac{1}{2}-\frac{B_\phi}{B}\right] - \left[ \frac{B_\phi+B_\mathrm{SO}}{B_e}\right]\nonumber\\
	&-\frac{1}{2}\ln\left[ \frac{B_\phi+B_\mathrm{SO}}{B_\phi}\right]-A_\mathrm{k}\frac{\sigma(0)}{G_0}B^2\,,
	\label{eq:WAL}
	\end{align}
where $G_0 = \frac{e^2}{\pi h}$ is the quantum of conductance and $\psi$ is the digamma function. $B_e=\hbar/(4eD\tau_e)$, $B_\phi=\hbar/(4eD\tau_\phi)$ and $B_\mathrm{SO}=\hbar/(4eD\tau_\mathrm{SO})$ are the elastic, inelastic, and spin-orbit effective fields related to the elastic scattering time $\tau_e$, the inelastic scattering time $\tau_\phi$, and the spin-orbit relaxation time $\tau_\mathrm{SO}$, respectively. In this case, $D=\frac{1}{2}v_\mathrm{F}^2\tau_e$ is the electronic diffusion constant in two dimensions and $v_\mathrm{F}$ the Fermi velocity. Finally, the parameter $A_\mathrm{K}$ is the Kohler term that accounts for the orbital magnetoconductance and is proportional to the square of the mobility of the 2DEG\,\cite{Macdonald1952}.
Using $B_\mathrm{SO}$ or $\tau_\mathrm{SO}$, respectively, we extracted the Rashba coefficient $\alpha_\mathrm{R}$ through $\tau_\mathrm{SO}=\hbar^4/4\alpha_\mathrm{R}^2m^22D$, where we assumed an effective electron mass of $m=0.7m_\mathrm{e}$ corresponding to mainly populated $d_\mathrm{xy}$ subbands. A similar evolution of the extracted coefficients with gate voltage and Ca doping can be observed for different gate voltage ranges (see SM\,\footnotemark[1]).

\end{document}